\documentclass[a4paper, 11pt]{article}

\usepackage[makeroom]{cancel}
\usepackage{color}
\usepackage{graphicx}
\graphicspath{{imgs/}{./}}
\usepackage{amsmath}
\usepackage{amssymb}
\usepackage{xspace}
\usepackage[numbers,compress]{natbib}
\usepackage[hyperfootnotes=false]{hyperref}
\usepackage{tcolorbox}
\usepackage{subcaption}
\usepackage{caption}
\usepackage{float}

\newlength{\fighskip} \fighskip=2pt
\newlength{\figvskip} \figvskip=3pt

\newcommand*{\figbox}[2]{{
\def\figscale{#1}
\def\arraystretch{0.8}
\arraycolsep=0pt
\begin{array}{c}
\vbox{\vskip\figscale\figvskip
\hbox{\hskip\figscale\fighskip
\includegraphics[scale=\figscale]{#2}}}
\end{array}}}

\usepackage{mciteplus}
\usepackage{dcolumn}
\usepackage{bm}
\usepackage{verbatim}
\usepackage{amscd}
\usepackage{setspace}
\usepackage{amsthm}
\usepackage{enumerate}
\usepackage{mathtools}
\usepackage[normalem]{ulem}
\usepackage{physics}
\usepackage{cleveref}

\theoremstyle{plain}
\newtheorem{theorem}{Theorem}

\theoremstyle{remark}

\theoremstyle{conjecture}

\theoremstyle{observation}

\theoremstyle{definition}

\theoremstyle{corollary}

\theoremstyle{definition}

\theoremstyle{definition}

\theoremstyle{result}
\newtheorem{definition}{Definition}
\theoremstyle{assumption}

\theoremstyle{definition}

\theoremstyle{problemma}

\theoremstyle{fact}

\DeclareMathOperator{\ind}{ind}

\begin{document}

\title{\bf Lattice Anomalies: Magical and Nonfactorizable}

\author{
Shunta Takahashi$^{1,3}$, Zhi Li$^{2}$, and Beni Yoshida$^{1,4}$ \\ [1em]
{\em \small $^1$Perimeter Institute for Theoretical Physics, Waterloo, Ontario N2L 2Y5, Canada} \\
{\em \small $^2$IBM Quantum, T.J. Watson Research Center, Yorktown Heights, NY 10598, USA} \\
{\em \small $^3$Department of Physics and Astronomy, University of Waterloo, Waterloo, Ontario N2L 3G1, Canada} \\
{\em \small $^4$Fundamental Quantum Science Program (FQSP), RIKEN, Wako 351-0198, Japan}
}
\date{}

\maketitle

\begin{abstract}

Lattice anomalies can obstruct onsiteability of symmetry operators while admitting symmetric short-range entangled (SRE) states.
Such anomalies exhibit fractional information flow along the boundary, even though this is forbidden for ordinary one-dimensional quantum cellular automata (QCAs).
We argue that this apparent puzzle can be resolved by emergent nonfactorizable Hilbert space structures on the boundary associated with symmetric SRE bulk states.
For Clifford lattice-anomalous symmetries, we prove that no symmetric stabilizer SRE state can exist and that any symmetric SRE state must carry extensive magic.
This obstruction follows from the fact that local Pauli stabilizer constraints lead to a Hilbert space that is factorizable up to local Clifford transformations and therefore cannot support fractional information flow.
We then investigate a non-Clifford lattice anomaly admitting a symmetric product state and identify the emergent nonfactorizable structure underlying its fractional boundary flow.
We introduce a matrix-valued index of the sector-dependent information flow and generalize the construction to realize fractional flow of $1/m$ for arbitrary integers $m\geq 2$.
Our results highlight the central role of emergent boundary constraints in understanding lattice anomalies and their implications for quantum entanglement and magic.

\end{abstract}

\clearpage


\section{Introduction}

Anomalies are among the most intriguing, yet subtle manifestations of symmetry in quantum physics~\cite{Adler1969axial,BellJackiw1969pcac}.
An anomalous symmetry may act consistently on a quantum system and obey the usual group law, but encounter an obstruction when one attempts to couple the system to background gauge fields \cite{tHooft1980naturalness, KapustinThorngren2014}.
Such anomalies have profound consequences for quantum field theories and quantum many-body systems, constraining their possible low-energy behavior and phases of matter \cite{McGreevy2023generalized}.
Despite their fundamental importance, the physical characterization of anomalous symmetries remains somewhat elusive.
Conventional approaches often identify anomalies through apparent inconsistencies, rather than through intrinsic properties of the symmetry itself.

For lattice systems, recent developments offer a more direct characterization of anomalous symmetries through their microscopic action on local spin degrees of freedom.
An ordinary global symmetry can be represented by a tensor product of local operators
\begin{equation}
U(g)=\bigotimes_j u_j(g),
\end{equation}
where each $u_j(g)$ satisfies the group law locally. This on-site structure provides a natural basis for defining local symmetry charges and coupling to gauge fields.
From this perspective, a circuit-based characterization of anomalous symmetries is an obstruction to \emph{onsiteability}, namely, the possibility of transforming a symmetry into an on-site form by a locality-preserving unitary~\cite{Shirley:2025yji}.

Anomalous symmetries can also impose strong constraints on the entanglement structure of symmetric quantum states.
Namely, for conventional 't Hooft anomalies and their higher-form generalizations, a pure state satisfying
\begin{equation}
U|\psi\rangle=e^{i\theta}|\psi\rangle
\end{equation}
must be long-range entangled (LRE), meaning that it cannot be prepared from a product state by any finite-depth local unitary circuit, even without requiring the circuit to preserve the symmetry~\cite{ChenLiuWen2011,GioiaWang2022,LessaChengWang2025,Li2025entanglement}.
Indeed, an onsiteable symmetry admits a symmetric SRE state, obtained by applying a finite-depth circuit to a suitable product state.
The obstruction to symmetric SRE states thus provides a direct signature of anomalous symmetry.

The converse, however, does not always hold for lattice systems.
Recent works have uncovered finite-order symmetries that obey the usual group law, yet cannot be transformed into an on-site form by finite-depth local circuits, even though they may admit symmetric SRE states~\cite{Tu:2025bqf,Shirley:2025yji, KapustinSopenko2025, KapustinXu2025, KawagoeShirley2025}. These findings motivate a broader notion of \emph{lattice anomalies}, which can be distinguished from conventional 't Hooft anomalies as follows:
\begin{equation}
\begin{aligned}
\text{'t Hooft anomaly} &\quad\Longrightarrow\quad \text{non-onsiteability and LRE}\\
\text{lattice anomaly} &\quad\Longrightarrow\quad \text{non-onsiteability}.
\end{aligned}
\end{equation}

One possible way to probe lattice anomalies is through the boundary action of a symmetry $U$ restricted to a finite region.
For concreteness, consider a two-dimensional lattice where the action of $U$ is truncated to a finite disk region $R$.
Although $U$ obeys the group law on the full system, the truncated symmetry $U|_{R}$ may leave a nontrivial transformation along the one-dimensional boundary $\partial R$ after repeated applications.
When the bulk is in a $U$-symmetric state, the truncated symmetry also preserves the state sufficiently far inside $R$, allowing us to focus on the nontrivial boundary dynamics.
Such boundary transformations are locality-preserving and can be described as quantum cellular automata (QCAs)~\cite{Schumacher:2004hix,Gross:2011yvb}.
In one dimension, QCAs are characterized by the Gross--Nesme--Vogts--Werner (GNVW) index, which measures the flow of quantum information, with translations of local degrees of freedom providing the simplest examples~\cite{Gross:2011yvb}.
Interestingly, some examples of lattice anomalies exhibit boundary dynamics corresponding to an apparent ``half-translation''  per symmetry application, which would be forbidden for an ordinary one-dimensional qubit QCA.
This unusual boundary flow provides a signature of the obstruction to transforming the original symmetry into an on-site form~\cite{Tu:2025bqf,Shirley:2025yji}.

At first sight, this fractional information flow poses a puzzle.
How can a half-translation arise when it is forbidden for an ordinary one-dimensional QCA?
A possible resolution may lie in the presence of symmetry constraints.
If the bulk admits a symmetric SRE state, its symmetry structure may impose nontrivial constraints on the effective boundary degrees of freedom.
Indeed, fractional information flow is known to occur in QCAs acting on operator algebras restricted by global symmetries.
A familiar example is Kramers--Wannier duality, which acts on the $\mathbb{Z}_2$-symmetric operator algebra and carries half the information flow of a qubit translation~\cite{Ma2026quantumcellular}.
This suggests that symmetry constraints may resolve the apparent conflict between fractional boundary flow and the quantization of ordinary one-dimensional QCA flow.

The electric--magnetic exchange symmetry of the toric code provides a physical realization of this mechanism, inducing a half-qubit flow through Kramers--Wannier duality on the effective boundary Ising algebra.
Here, the global $\mathbb{Z}_2$ symmetry restriction is inherited from the LRE bulk, namely the toric code state~\cite{Tu:2025bqf}.
For a symmetric SRE bulk state, however, the induced constraints are local and need not lead to such a global symmetry restriction.
Moreover, it is known that one-dimensional QCAs subject to locally generated Pauli stabilizer constraints still exhibit integer-quantized information flow, under suitable assumptions~\cite{Aasen:2023pjk}.
Thus, imposing local constraints does not automatically allow fractional information flow.
What kinds of local constraints, then, can accommodate the anomalous boundary dynamics while remaining compatible with an SRE bulk state?

\subsection{Clifford lattice anomaly}

A natural question is whether fractional information flow can be accommodated by constraints arising from conventional local unitary symmetries.\footnote{
Here, by conventional local unitary symmetries, we loosely mean locally factorizable, group-like symmetries, possibly after finite-depth local unitary transformations.
We do not intend this as a general characterization of commuting unitary constraints.
}
We begin with the particularly tractable case of Pauli stabilizer constraints, whose algebraic structure is preserved under Clifford evolution.
This motivates us to investigate Clifford lattice-anomalous symmetries and their implications for symmetric stabilizer SRE states.

Our first result establishes an entanglement obstruction for Clifford lattice anomalies.

\begin{theorem}[informal]
Consider a finite-order Clifford symmetry exhibiting anomalous boundary QCA flow on a two-dimensional lattice of prime-dimensional qudits. Any symmetric state $|\psi\rangle$ must satisfy one of the following:
\begin{enumerate}
\item $|\psi\rangle$ is long-range entangled (LRE).
\item $|\psi\rangle$ is short-range entangled (SRE), but non-stabilizer.
\end{enumerate}
In particular, no symmetric state can be prepared from a product state by a finite-depth Clifford circuit.
\end{theorem}

This result applies to a canonical example of lattice anomalies, the Clifford realization of electric--magnetic exchange in the toric code~\cite{Tu:2025bqf}.\footnote{To the best of our knowledge, the existence of a symmetric SRE state for the particular Clifford electric--magnetic exchange symmetry $U_{em}$ has not been established. Interestingly, an on-site $\mathbb{Z}_2$ symmetry exchanging $e$ and $m$ anyons has been constructed in a different microscopic model with toric-code topological order~\cite{HeinrichBurnellFidkowskiLevin2016}. Being on-site, this symmetry admits symmetric product states and carries no anomalous boundary QCA flow.}

The key observation behind the theorem is that, if a symmetric SRE state could be prepared by a Clifford finite-depth circuit, the effective boundary dynamics would be subject to local Pauli stabilizer constraints.
Crucially, the resulting constrained Hilbert space is factorizable up to local Clifford transformations~\cite{Aasen:2023pjk}, and the information flow is therefore subject to the usual integer quantization of the QCA index.
This contradicts the fractional flow associated with the lattice anomaly.

The theorem leaves open the possibility of symmetric non-stabilizer SRE states, for which the induced boundary constraints need not be of Pauli type.
Such states necessarily require non-Clifford resources, commonly referred to as \emph{magic} in quantum information theory \cite{Bravyi:2004isx,VeitchMousavianGottesmanEmerson2014}.
We also show that any finite-depth preparation of a symmetric SRE state requires $\Omega(L^2)$ non-Clifford gates and non-stabilizerness (magic), where $L$ is the linear system size.
Thus, symmetric SRE states must carry extensive magic resources in the sense of their non-stabilizerness.

\subsection{Fractional flow from nonfactorizable constraints}

Our second result identifies another mechanism for fractional information flow, arising from an intrinsically nonfactorizable boundary Hilbert space.
We revisit the lattice-anomalous symmetry constructed by Shirley et al.~\cite{Shirley:2025yji}, which is implemented by a non-Clifford finite-depth circuit and admits a symmetric product state despite inducing an apparent half-translation of quantum information along the boundary.

When the bulk is fixed in this symmetric product state, the effective one-dimensional boundary dynamics is subject to local constraints.
In particular, the allowed states of certain boundary qubits depend on neighboring sector spins $s_j=\pm1$.
The resulting Hilbert space has a direct-sum structure
\begin{equation}
\mathcal H_{\mathrm{phys}}
=
\bigoplus_{\{s_j\}}
\bigotimes_j \mathcal H_{s_{j-1},s_j},
\qquad
B_{ab}:=\dim\mathcal H_{a,b},
\qquad
B=
\begin{pmatrix}
4&4\\
2&4
\end{pmatrix}.
\end{equation}
Unlike an ordinary tensor-product Hilbert space, its dimension grows with an irrational effective dimension per unit cell, $4+2\sqrt{2}$, reflecting the intrinsically nonfactorizable structure imposed by the local constraints.\footnote{
The irrational effective dimension implies that this structure cannot be transformed into an ordinary tensor-product Hilbert space by finite-depth local unitary transformations, even after blocking finitely many sites.
Thus, although the constraints are locally imposed, the resulting nonfactorizable structure cannot be removed by local changes of basis.
}

Crucially, the boundary dynamics transports quantum information differently depending on the local sector spins.
This motivates a sector-resolved description of information flow, generalizing the usual scalar QCA index to account for the different numbers of states available in each sector.
In the present example, the transported multiplicities are described by the matrix
\begin{equation}
C=
\begin{pmatrix}
0&2\\
1&0
\end{pmatrix},
\qquad
C^2=2I.
\end{equation}
The off-diagonal entries indicate whether one qubit or no independent qubit crosses the boundary, depending on the sector.
After two applications, the sector returns to its original value and one qubit is transported, corresponding to a fractional information flow of $\nu(C)=1/2$ per application.
We further generalize this construction to obtain fractional flows of $1/m$ for arbitrary integers $m\geq2$.

Our construction provides a concrete resolution of the puzzle raised above.
Unlike the half-integer flow associated with electric--magnetic exchange in the toric code, which relies on long-range entanglement and a global $\mathbb{Z}_2$ constraint, the fractional flow here arises from local constraints with an intrinsically nonfactorizable Hilbert-space structure and can coexist with a symmetric SRE bulk state.
Thus, the same fractional flow index can have distinct microscopic origins.

\section{Lattice anomaly and boundary QCA}

We begin by formulating lattice anomalies in terms of boundary information flow.

A quantum cellular automaton (QCA) is a reversible transformation of operators that preserves locality~\cite{Schumacher:2004hix,Gross:2011yvb}.
More precisely, it maps any local operator to an operator supported within a bounded distance of its original support, and the same holds for its inverse.
An ordinary QCA acts on the full operator algebra of a tensor-product Hilbert space, without imposing additional constraints on the allowed states.
Finite-depth local unitaries (FDLUs) form a class of QCAs that are regarded as trivial, and QCAs are classified up to composition with FDLUs.
A simple example of a nontrivial QCA is lattice translation, which shifts every local degree of freedom by one site and cannot be implemented by an FDLU.

In one dimension, ordinary QCAs are fully characterized by the Gross-Nesme-Vogts-Werner (GNVW) index, which measures the net transport of quantum information across a spatial cut
\cite{Gross:2011yvb}.
The index admits several equivalent formulations, including algebraic definitions based on operator algebras and information-theoretic formulations based on entropic quantities~\cite{Kitaev2006Anyons,Gross:2011yvb,RanardWalterWitteveen2022}.
The quantization of the index takes a particularly simple form for a chain of qudits of prime dimension $p$.\footnote{For a composite local dimension $d=pq$, one can translate only the $p$-dimensional factor of each site.
}
We use the additive normalization
\begin{equation}
\ind(\alpha)
:=\log_p\operatorname{Ind}_{\mathrm{GNVW}}(\alpha)
\in\mathbb{Z}.
\label{eq:additive-QCA-index}
\end{equation}
Intuitively, the index measures the imbalance between the quantum degrees of freedom transported to the right and to the left.
For example, transporting subsystems of dimensions $d_R=p^{n_R}$ and $d_L=p^{n_L}$
in opposite directions gives $\ind(\alpha)=n_R-n_L$.
In particular, translation by one qudit to the right has index $1$, while translation to the left has index $-1$.

The index satisfies several important properties.
First, it vanishes for any FDLU $V$,
\begin{equation}
\ind(V)=0.
\end{equation}
Second, it is additive under composition,
\begin{equation}
\ind(U_1U_2)=\ind(U_1)+\ind(U_2).
\end{equation}
These properties imply that the index is unchanged by finite-depth
modifications of the dynamics,
\begin{equation}
\ind(VU)=\ind(UV)=\ind(U),
\qquad V\in\mathrm{FDLU}.
\end{equation}
Thus, the index captures information flow that cannot be altered by FDLUs.

\begin{figure}[t]
\centering
\includegraphics[width=0.36\textwidth]{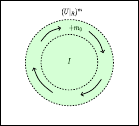}
\caption{
After $m$ applications, the truncated symmetry acts trivially in the interior of $R$ but leaves a one-dimensional QCA with index $m_0$ near its boundary.}
\label{fig:lattice-anomaly-boundary-qca}
\end{figure}

We now consider an FDLU symmetry $U$ of order $m$ on a two-dimensional lattice of $p$-dimensional qudits,
\begin{equation}
U^m=I.
\end{equation}
For a disk $R$, we define the truncated symmetry $U|_R$ by retaining only those gates of the circuit $U$ whose supports are entirely contained in $R$.
After $m$ applications, $(U|_R)^m$ acts trivially in the interior of $R$, but may leave a nontrivial locality-preserving transformation near its boundary $\partial R$,
\begin{equation}
(U|_R)^m
=U_{\mathrm{QCA}}^{(\partial R)}
\otimes I^{(\operatorname{int}R)}.
\label{eq:boundary-QCA}
\end{equation}
Since this residual transformation is supported within a finite-width neighborhood of $\partial R$, we can regard it as a one-dimensional QCA on this boundary region (see Fig.\,\ref{fig:lattice-anomaly-boundary-qca}).

Importantly, this QCA acts on the full tensor-product Hilbert space of the boundary degrees of freedom, so its GNVW index is well-defined.
We denote its additive index by
\begin{equation}
m_0:=\ind\bigl(U_{\mathrm{QCA}}^{(\partial R)}\bigr).
\end{equation}
Different finite-depth circuit decompositions of the same symmetry operator $U$ can lead to different truncations $U|_R$.
Although these truncations may differ by a nontrivial QCA supported near $\partial R$, the boundary QCAs obtained after $m$ applications have indices that differ only by integer multiples of $m$.
Let $U'|_R$ be another truncation of the same symmetry $U$, and define $V=(U'|_R)(U|_R)^{-1}$.
Since the two truncations agree with $U$ deep inside $R$, $V$ defines a QCA supported near the boundary $\partial R$.
We have
\begin{equation}
(U'|_R)^m
=
V\bigl((U|_R)V(U|_R)^{-1}\bigr)
\cdots
\bigl((U|_R)^{m-1}V(U|_R)^{1-m}\bigr)
(U|_R)^m.
\end{equation}
Since $U|_R$ is a finite-depth circuit, each conjugate $(U|_R)^k V(U|_R)^{-k}$ has the same QCA index as $V$.
By additivity of the index, the two boundary indices therefore differ by $m\ind(V)$.
Thus, while $m_0$ itself may depend on the truncation, $m_0$ modulo $m$ is independent of this choice.

This motivates the following characterization of lattice anomalies.

\begin{definition}[Lattice anomaly]
\label{def:lattice-anomaly}
Let $U$ be an FDLU symmetry of finite order $m$, with $U^m=I$.
We say that $U$ exhibits a \emph{lattice anomaly} if, for every sufficiently large disk $R$, the boundary QCA index satisfies
\begin{equation}
\frac{m_0}{m}\notin\mathbb{Z},
\qquad
m_0:=\ind\bigl(U_{\mathrm{QCA}}^{(\partial R)}\bigr).
\label{eq:clifford-lattice-anomaly}
\end{equation}
\end{definition}

The condition $m_0/m\notin\mathbb{Z}$ means that the boundary flow accumulated after $m$ symmetry operations cannot be obtained by repeating an ordinary one-dimensional QCA $m$ times.
Heuristically, the symmetry induces a ``fractional flow $m_0/m$" per application.
Note that a nonzero boundary index $m_0$ alone does not imply a lattice anomaly in this sense.

An example is the order-four Clifford realization of electric--magnetic exchange in the $\mathbb{Z}_2$ toric code, for which $m=4$ and $m_0=2$ \cite{Tu:2025bqf}.
Its effective half-qubit flow can be understood through Kramers--Wannier duality on the $\mathbb{Z}_2$-symmetric boundary Ising algebra \cite{Tu:2025bqf,Ma2026quantumcellular}.
In the Jordan--Wigner representation, this duality translates Majorana modes by one Majorana site, corresponding to half the spacing between complex fermions.
This fractional flow is possible because the duality acts on a symmetry-restricted operator algebra, rather than the full operator algebra of an ordinary qubit chain.

\section{Clifford lattice anomaly}
\label{sec:lattice-anomaly}

We now show that the lattice anomaly imposes a strong constraint on symmetric states when the symmetry is Clifford.

\begin{theorem}[Clifford obstruction]
\label{thm:clifford-lattice-anomaly-lre}
Let $U$ be a finite-order Clifford symmetry on a
two-dimensional lattice of qudits of prime dimension $p$,
satisfying the lattice anomaly condition
\eqref{eq:clifford-lattice-anomaly}.
If a state $|\psi\rangle$ is invariant under $U$,
\begin{equation}
U|\psi\rangle=e^{i\theta}|\psi\rangle,
\label{eq:lattice-anomaly-symmetric-state}
\end{equation}
then $|\psi\rangle$ cannot be prepared from
$|0\rangle^{\otimes n}$ by any Clifford FDLU.
\end{theorem}

Here, a Clifford symmetry is a finite-depth local unitary whose conjugation action preserves the Pauli group.
Importantly, we do not require its finite-depth circuit decomposition to consist of Clifford gates.\footnote{
A Clifford unitary admitting a finite-depth circuit decomposition need not admit one consisting entirely of Clifford gates.
This distinction can be important in higher dimensions (see, for instance, Ref.\,\cite{sun2026clifford}).
Our theorem applies to the more general class, requiring only that the full symmetry operator be Clifford.
}

The theorem implies that a symmetric SRE state cannot be prepared by a Clifford FDLU.
The Clifford assumption is essential, as non-Clifford lattice-anomalous symmetries can admit symmetric product states~\cite{Shirley:2025yji}.
The proof relies on additional local stabilizer constraints that emerge in the boundary dynamics, as we explain below.

\subsection{QCAs on constrained Hilbert spaces}

Before proving the theorem, it is useful to clarify how QCAs behave when the allowed Hilbert space is subject to constraints.
Unlike an ordinary QCA, which acts on the full tensor-product Hilbert space, a constrained QCA acts only on a subspace of the original Hilbert space, and the dynamics must preserve this subspace.
Simply restricting the allowed states does not necessarily produce a well-defined QCA.

To illustrate this point, consider a chain of $2L$ qudits of prime dimension $p$, with periodic boundary conditions.
Suppose that every even site is fixed to $|0\rangle$, while the odd sites are unconstrained
\begin{equation}
\mathcal H_{\mathrm{odd}}
=
\bigotimes_{j=1}^{L}
\left(\mathbb C^p_{2j-1}\otimes |0\rangle_{2j}\right).
\end{equation}
Under the unit translation $T:|x\rangle_j\mapsto|x\rangle_{j+1}$, the unconstrained degrees of freedom move from odd sites to even sites, so that
\begin{equation}
T:\mathcal H_{\mathrm{odd}}\longrightarrow\mathcal H_{\mathrm{even}},
\qquad
T:\mathcal H_{\mathrm{even}}\longrightarrow\mathcal H_{\mathrm{odd}},
\end{equation}
where $\mathcal H_{\mathrm{even}}$ is obtained by fixing the odd sites to $|0\rangle$ instead.

\begin{figure}[!t]
\centering
\includegraphics[scale=0.8]{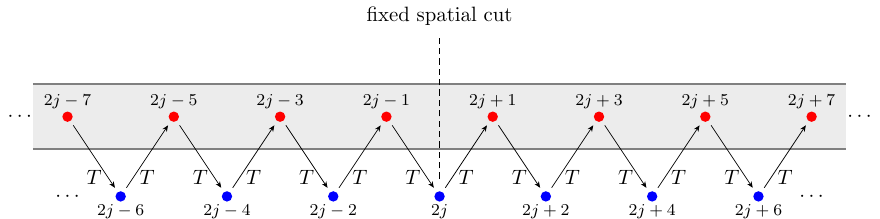}
\caption{Translation $T$ alternates between odd (red) and even (blue) sites.
For qudits initially free on odd sites, one crosses the fixed spatial cut every two applications of $T$.}
\label{fig:alternating-translation}
\end{figure}

At first sight, this evolution appears to exhibit fractional information flow if we count only the unconstrained qudits on the odd sites (see Fig.\,\ref{fig:alternating-translation}).
Since the freely varying qudits occupy every other site, one such qudit crosses a fixed spatial cut only once every two applications of $T$.
One might therefore be tempted to assign an information flow of $1/2$ qudit per application.

However, this interpretation is incorrect.
Although $T$ is an ordinary QCA on the full Hilbert space, it does not define a QCA on $\mathcal H_{\mathrm{odd}}$, since it maps this subspace to the different subspace $\mathcal H_{\mathrm{even}}$.
Only $T^2$ preserves $\mathcal H_{\mathrm{odd}}$, and its action on the unconstrained qudits is simply translation by one logical site, with integer index $\ind(T^2|_{\mathcal H_{\mathrm{odd}}})=1$.
Thus, the apparent fractional flow arises from alternating between two different constrained Hilbert spaces, rather than from a QCA acting on a fixed constrained Hilbert space.

This example illustrates the essential requirement for a constrained QCA.
More generally, consider a constrained Hilbert space
\begin{equation}
\mathcal H_{\mathrm{sub}}\subseteq\mathcal H=\bigotimes_j\mathcal H_j,
\end{equation}
where the allowed states satisfy certain constraints, typically those imposed by projectors
\begin{align}
\mathcal H_{\mathrm{sub}}:=\{|\psi\rangle\in\mathcal{H}\mid \Pi_a|\psi\rangle=|\psi\rangle,\,\forall a\!:\!\text{index of projectors}\}.
\end{align}
A reversible transformation $\mathcal H_{\mathrm{sub}}\!\rightarrow\!\mathcal H_{\mathrm{sub}}$ must preserve this subspace and act in a locality-preserving manner on operators within the constrained Hilbert space.
Another familiar example is a constrained Hilbert space under global $\mathbb Z_2$ symmetry $G=\bigotimes_j X_j$, where one may restrict the Hilbert space to the $G=+1$ sector.
In this case, the constraining projector is simply given by $\Pi=\frac{1+G}{2}$.
The algebra of $\mathbb Z_2$-symmetric operators preserving this constrained Hilbert space is generated by $X_j$ and $Z_jZ_{j+1}$, and Kramers--Wannier duality acts as a locality-preserving transformation on it~\cite{Ma2026quantumcellular}.

In the proof of Theorem~\ref{thm:clifford-lattice-anomaly-lre} below, we encounter a constrained Hilbert space that emerges naturally from the existence of a symmetric stabilizer SRE state.
We will show that additional local stabilizer constraints arise near the boundary and form an invariant group under the effective boundary dynamics.
This allows us to construct a QCA on the resulting constrained logical algebra.

\subsection{Emergence of local stabilizer constraints}
\label{subsec:emergent-stabilizers}

Although $U$ is Clifford, its truncation $U|_R$ need not be Clifford, since the finite-depth circuit decomposition may involve non-Clifford gates.
As we see below, this subtlety does not affect our argument.

We prove Theorem~\ref{thm:clifford-lattice-anomaly-lre} by contradiction.
Suppose that a $U$-symmetric state $|\psi\rangle$ can be prepared by a Clifford FDLU $V$,
\begin{equation}
|\psi\rangle=V|0\rangle^{\otimes n}.
\label{eq:lattice-anomaly-preparation}
\end{equation}
Absorbing an overall phase into $U$, we can assume $U|\psi\rangle=|\psi\rangle$.
Conjugating the symmetry by $V$, we obtain another Clifford unitary $\widetilde U=V^\dagger U V$ satisfying
\begin{equation}
\widetilde U|0\rangle^{\otimes n}=|0\rangle^{\otimes n}.
\end{equation}
Since conjugation by an FDLU does not change the boundary QCA index, $\widetilde U$ inherits the same lattice anomaly as $U$.

\begin{figure}[t]
\centering
\includegraphics[width=0.3\textwidth]{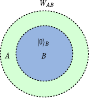}
\caption{
The interior disk $B$ and surrounding annulus $A$, which extends beyond the truncation boundary $\partial R$.
The annulus is chosen sufficiently thick so that the truncated evolution leaves $B$ in the product state $|0\rangle_B$, while $W_{AB}^m$ acts only near $\partial R$.
}
\label{fig:lattice-anomaly-AB}
\end{figure}

Consider a sufficiently large disk $R$ and the truncated symmetry
\begin{equation}
W_{AB}:=V^\dagger(U|_R)V.
\label{eq:WAB-definition}
\end{equation}
We divide a neighborhood of $R$ into a deep interior disk $B$ and a surrounding annulus $A$, as illustrated in Fig.~\ref{fig:lattice-anomaly-AB}.
The annulus $A$ extends beyond the original boundary $\partial R$, since conjugation by $V$ can spread the support of $U|_R$ outside $R$.
The distance between $B$ and the truncation boundary must be large enough so that operators initially supported in $B$ cannot reach the truncation boundary during the first $m-1$ applications of $W_{AB}$.
The required thickness therefore depends on $m$ and the locality range of the dynamics, but remains bounded independently of the system size.
Although $W_{AB}$ may couple $A$ and $B$, its $m$-th power acts only near $\partial R$,
\begin{equation}
W_{AB}^m=U_{\mathrm{QCA}}^{(A)}\otimes I_B,
\qquad
\ind\bigl(U_{\mathrm{QCA}}^{(A)}\bigr)=m_0.
\label{eq:WAB-mth-power}
\end{equation}

Because $\widetilde U$ preserves the product state and $W_{AB}$ agrees with $\widetilde U$ sufficiently far inside $R$, the truncated evolution cannot disturb the state in $B$.
More precisely, for $0\leq t<m$, locality implies
\begin{equation}
W_{AB}^t|0\rangle_A|0\rangle_B
=
|\phi_t\rangle_A|0\rangle_B.
\label{eq:WAB-product-interior}
\end{equation}
Since $W_{AB}^m$ acts only on $A$, this property extends to all integer $t$, including negative values.\footnote{
For any $t\in\mathbb Z$, write $t=qm+s$ with $0\leq s<m$.
Since $(W_{AB}^m)^q$ acts only on $A$, it leaves the state in $B$ unchanged, even when $q<0$.
}

This observation might suggest that we can eliminate the interior degrees of freedom and describe the dynamics entirely on the annulus.
However, the fact that $B$ remains fixed for the particular state $|0\rangle_A|0\rangle_B$ does not guarantee that it remains fixed for arbitrary states on $A$.
Since $W_{AB}$ couples $A$ and $B$, arbitrary states on $A$ may induce excitations in $B$.
To obtain a well-defined constrained QCA, we must identify additional constraints on $A$ that prevent such excitations and remain invariant under repeated applications of $W_{AB}$.
This is not automatic, since imposing successive constraints could continue indefinitely or eliminate all degrees of freedom on $A$.

The Clifford structure and finite order of the symmetry provide a way to construct such an invariant set of local constraints.
The starting point is the interior product state $|0\rangle_B$, which is stabilized by the single-site Pauli operators $Z_{j,B}$ for every $j\in B$.
Due to eq. (\ref{eq:WAB-product-interior}), these single-site Pauli operators also stabilize the time-evolved state,
\begin{equation}
Z_{j,B}W_{AB}^t|0\rangle^{\otimes n}
=
W_{AB}^t|0\rangle^{\otimes n},
\qquad t\in\mathbb Z.
\end{equation}
Applying this relation at time $-t$ and conjugating by $W_{AB}^t$, we obtain
\begin{equation}
\left(W_{AB}^t Z_{j,B}W_{AB}^{-t}\right)
|0\rangle^{\otimes n}
=
|0\rangle^{\otimes n}.
\label{eq:conjugated-Z-in-S0}
\end{equation}
Since $W_{AB}$ agrees with $\widetilde U$ sufficiently far inside $R$, locality implies
\begin{equation}
W_{AB}^t Z_{j,B}W_{AB}^{-t}
=
\widetilde U^t Z_{j,B}\widetilde U^{-t},
\qquad 0\leq t<m.
\end{equation}
The right-hand side is a Pauli operator because $\widetilde U$ is Clifford.
Since it stabilizes $|0\rangle^{\otimes n}$, it must be $Z$-type.
Note that the construction of the local stabilizer constraints does not require $W_{AB}$ itself to be Clifford.

We therefore consider the group generated by the entire orbit of the interior stabilizers,
\begin{equation}
\overline{\mathcal S}_{AB}
=
\left\langle
W_{AB}^t Z_{j,B}W_{AB}^{-t}
\;\middle|\;
j\in B,\quad 0\leq t<m
\right\rangle.
\label{eq:SAB-definition}
\end{equation}
All generators are $Z$-type Pauli operators, and their supports remain local because $W_{AB}$ is locality-preserving and $m$ is finite.
Moreover, since $W_{AB}^m$ acts trivially on $B$, the orbit closes after $m$ applications.
Consequently, the stabilizer group is invariant under the evolution,
\begin{equation}
W_{AB}\overline{\mathcal S}_{AB}W_{AB}^{-1}
=
\overline{\mathcal S}_{AB}.
\label{eq:SAB-invariance}
\end{equation}
Since $\overline{\mathcal S}_{AB}$ contains all the original stabilizers $Z_{j,B}$, we can eliminate the $B$ components of its generators and write
\begin{equation}
\overline{\mathcal S}_{AB}
=
\left\langle
\overline{\mathcal S}_A,
\overline{\mathcal S}_B
\right\rangle,
\qquad
\overline{\mathcal S}_B
=
\langle Z_{j,B}\mid j\in B\rangle.
\label{eq:SAB-decomposition}
\end{equation}
Here $\overline{\mathcal S}_A$ is generated by the $A$ components of stabilizers in eq. (\ref{eq:SAB-definition}).

\begin{figure}[t]
\centering
\includegraphics[width=\textwidth]{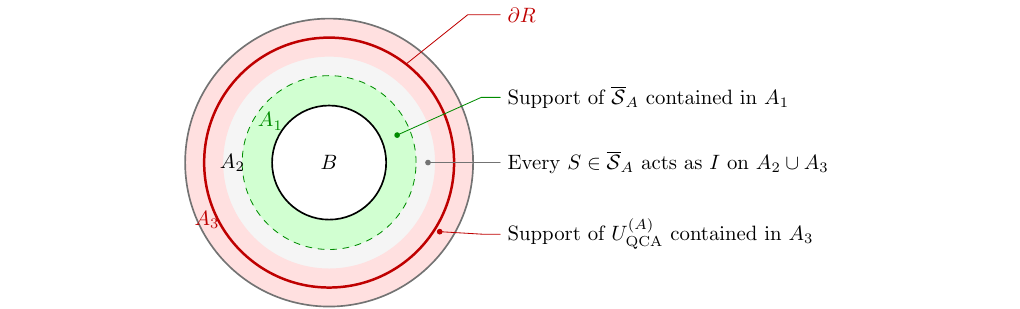}
\caption{
Spatial separation of the stabilizer constraints and the boundary QCA.
The annulus $A=A_1\cup A_2\cup A_3$ surrounds the interior disk $B$ and extends beyond $\partial R$.
The inner band $A_1$ contains the additional stabilizer constraints, while the outer band $A_3$ contains the boundary QCA generated by $W_{AB}^m$.
The intermediate region $A_2$ separates their supports.
}
\label{fig:annulus-stabilizer-support}
\end{figure}

The stabilizers in $\overline{\mathcal S}_A$ arise from the interior operators $Z_{j,B}$ under at most $m-1$ applications of $W_{AB}$, so their supports extend only a bounded distance beyond $B$.
More explicitly, we divide the annulus into three regions $A=A_1\cup A_2\cup A_3$, as illustrated in Fig.~\ref{fig:annulus-stabilizer-support}.
The inner band $A_1$, adjacent to $B$, contains the supports of all additional stabilizers in $\overline{\mathcal S}_A$.
The outer band $A_3$, surrounding $\partial R$, contains the boundary QCA generated by $W_{AB}^m$.
By choosing $B$ sufficiently far inside $R$, these bands can be separated by an intermediate region $A_2$.
Thus, the stabilizer constraints in $\overline{\mathcal S}_A$ act trivially on $A_2\cup A_3$, while $W_{AB}^m$ acts trivially on $A_1\cup A_2$.
In particular, the additional constraints leave the degrees of freedom carrying the original boundary information flow unaffected.

We define a constrained Hilbert space on $A$ using the stabilizer group $\overline{\mathcal S}_{A}$,
\begin{equation}
\mathcal H_A^{\mathrm{phys}}
=
\left\{
|\phi\rangle\in\mathcal H_A
\;\middle|\;
S|\phi\rangle=|\phi\rangle,
\quad
\forall S\in\overline{\mathcal S}_A
\right\}.
\label{eq:annulus-constrained-H}
\end{equation}
Because $\overline{\mathcal S}_{AB}$ is invariant under $W_{AB}$, the subspace $\mathcal H_A^{\mathrm{phys}}\otimes|0\rangle_B$ is preserved by the evolution:
\begin{equation}
    W_{AB}^t |\phi\rangle_A \otimes |0\rangle_B \in \mathcal H_A^{\mathrm{phys}}\otimes|0\rangle_B, \qquad \forall |\phi\rangle_A\in \mathcal H_A^{\mathrm{phys}}.
\end{equation}
The invariance established in eq.\,\eqref{eq:WAB-product-interior} for the initial product state now holds for every state in the constrained Hilbert space.

We can therefore eliminate the frozen interior degrees of freedom and describe the dynamics entirely on the annulus $A$.
The corresponding logical algebra $\mathfrak L$ is defined by
\begin{align}
\mathfrak{N}
&=
\{O\mid \operatorname{supp}(O)\subseteq A,\ [O,S]=0,\ \forall S\in\overline{\mathcal S}_A\},\\
\mathfrak{L}
&=
\mathfrak{N}/\langle S-I\mid S\in\overline{\mathcal S}_A\rangle,
\end{align}
where operators differing by stabilizer constraints are identified.
Since $W_{AB}$ preserves the constrained Hilbert space with the interior fixed to $|0\rangle_B$ (eq.\,\eqref{eq:SAB-invariance}), it induces a transformation $\alpha:\mathfrak L\to\mathfrak L$.
Explicitly, a logical operator represented by $O$ on $A$ is mapped to the logical operator represented by
\begin{equation}
{}_B\langle 0|W_{AB}(O\otimes I_B)W_{AB}^\dagger|0\rangle_B.
\end{equation}
Taking this matrix element eliminates the frozen interior degrees of freedom without enlarging the support of the operator.
This transformation and its inverse are both locality-preserving.
Thus, after grouping the qudits across the finite width of the annulus, $\alpha$ defines a one-dimensional QCA on the constrained logical algebra $\mathfrak{L}$.

It remains to determine the possible information flow of the QCA $\alpha$ on this constrained Hilbert space.
Although the local stabilizer constraints prevent the Hilbert space from having an ordinary tensor-product structure, Pauli stabilizer constraints can be simplified by finite-depth Clifford circuits.
This intuition was made precise by the structure theorem for one-dimensional Pauli stabilizer groups~\cite{Aasen:2023pjk}.
Specifically, finite-depth Clifford circuits reduce the stabilizer constraints to decoupled local constraints and Ising chains, each of which effectively encodes a single qudit.
For Ising chains of bounded length, these encoded qudits can be localized by finite-depth Clifford circuits, leaving an ordinary tensor-product structure.

There is, however, a subtlety concerning long Ising chains.
The structure theorem allows Ising chains of unbounded length, including those winding around the entire annulus.
Following the approach of Ref.\,\cite{Aasen:2023pjk}, we address this subtlety by working on the infinite chain.
To this end, we cut the annulus at an arbitrary position and periodically repeat the microscopic circuit and the local stabilizer generators along an infinite chain, including those crossing the cut.
This defines a constrained QCA $\widetilde{\alpha}$ on the infinite chain.
As explained in Appendix~\ref{app:periodic-lift}, all finite Ising chains in this periodic extension have uniformly bounded lengths, while infinite Ising chains contribute only classical degrees of freedom that can be fixed consistently with the dynamics.
We thus obtain an ordinary QCA $\beta$ on a tensor product of $p$-dimensional qudits, for which the usual GNVW index is well-defined even if $\beta$ is not Clifford.
We then define the index of $\alpha$ through this extension,
\begin{equation}
\ind_{\overline{\mathcal S}_A}(\alpha)
:=
\ind(\beta).
\end{equation}
The integer quantization and additivity of the GNVW index~\cite{Gross:2011yvb} therefore imply that $\ind_{\overline{\mathcal S}_A}(\alpha)\in\mathbb Z$ and $\ind_{\overline{\mathcal S}_A}(\alpha^m)=m\ind_{\overline{\mathcal S}_A}(\alpha)$, where we use the same periodic extension and reduction for all powers of $\alpha$.

Finally, we show that the index of $\alpha^m$ coincides with the original boundary QCA index $m_0$.
Since the stabilizer constraints are supported in $A_1$, while $W_{AB}^m$ acts only in $A_3$, the $m$-th power $\alpha^m$ reproduces the original boundary QCA on the unconstrained degrees of freedom in $A_3$ and acts trivially on the remaining logical degrees of freedom.
Its index therefore agrees with the original boundary index $m_0$.
Consequently,
\begin{equation}
m_0
=\ind_{\overline{\mathcal S}_A}(\alpha^m)
=m\ind_{\overline{\mathcal S}_A}(\alpha)
\in m\mathbb Z,
\end{equation}
contradicting the lattice anomaly condition $m_0/m\notin\mathbb Z$.
This completes the proof of Theorem~\ref{thm:clifford-lattice-anomaly-lre}.

\subsection{Extensive magic in symmetric SRE states}
\label{sec:extensive-magic}

The preceding theorem implies that symmetric SRE states must be non-stabilizer under a Clifford lattice-anomalous symmetry.
To quantify their magic, we consider the stabilizer-overlap measure
\begin{equation}
F_{\mathrm{stab}}(\psi)
:=
\max_{|s\rangle:\,\mathrm{stabilizer}}
|\langle s|\psi\rangle|^2,
\qquad
M(\psi):=-\log_2 F_{\mathrm{stab}}(\psi),
\label{eq:geometric-magic}
\end{equation}
where the maximum is over all pure stabilizer states.
Here, we show that, for a two-dimensional system with $n=\Theta(L^2)$ prime-dimensional qudits and a Clifford lattice-anomalous symmetry $U$ of fixed order, any $U$-symmetric SRE state satisfies
\begin{equation}
M(\psi)=\Omega(L^2).
\label{eq:extensive-stabilizer-magic}
\end{equation}

\begin{figure}[!t]
\centering
\includegraphics[width=0.8\textwidth]{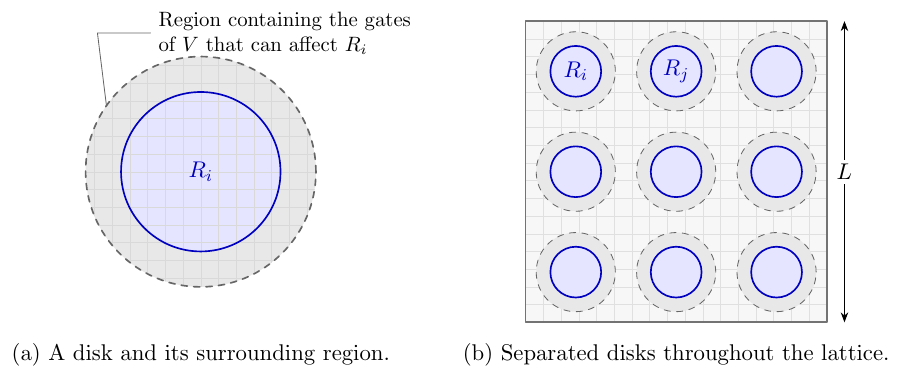}
\caption{Separated disks for the stabilizer-overlap argument.
Each dashed boundary encloses the disk and all gates of $V$ that can affect its reduced state.
The disjoint surrounding regions ensure that the reduced states on $R_1,\ldots,R_N$ factorize.}
\label{fig:separated-magic-disks}
\end{figure}

To see this, consider a symmetric SRE state $|\psi\rangle=V|0\rangle^{\otimes n}$ prepared by a local circuit $V$ of constant depth $D=O(1)$.
Following the local-to-global overlap argument of Ref.\,\cite{Li2025entanglement}, we choose $N=\Theta(L^2)$ sufficiently large but fixed-size disks $R_1,\ldots,R_N$, separated so that their backward light cones under $V$ are disjoint (see Fig.\,\ref{fig:separated-magic-disks}).
The reduced state on these disks then factorizes; $\rho_{R_1\cup\cdots\cup R_N}
=
\bigotimes_{i=1}^N\rho_{R_i}$.
The local stabilizer obstruction ensures that each reduced state $\rho_{R_i}$ is separated from every stabilizer projection state by a finite distance,
\begin{equation}
\inf_{\sigma_i\in\mathrm{SP}(R_i)}
\|\rho_{R_i}-\sigma_i\|_1
\geq\delta>0,
\label{eq:local-stabilizer-gap}
\end{equation}
where $\mathrm{SP}(R_i)$ denotes the set of normalized stabilizer projectors.
Since the circuit depth and patch size are fixed, $\delta$ can be chosen independently of $L$.

Now consider an arbitrary global stabilizer state $|s\rangle$.
We can compare it with $|\psi\rangle$ by performing generalized Pauli measurements sequentially on the disks~\cite{ZhangKimBaoVijay2026}.
After each measurement, the conditional comparison state remains a stabilizer state, while the reduced states of $|\psi\rangle$ on the remaining disks are unchanged by the factorization above.
Thus, the local separation bound applies at every step.

Since Pauli operators form a complete basis and each patch has fixed dimension, the local separation guarantees a measurement with a finite fidelity loss $\epsilon>0$, independent of $L$.
By choosing the measurements adaptively, we can accumulate this loss over all $N$ disks.
Since fidelity never decreases under measurements, we get
\begin{equation}
|\langle s|\psi\rangle|^2
\leq(1-\epsilon)^N.
\end{equation}
This bound holds for every stabilizer state $|s\rangle$, so we conclude
\begin{equation}
M(\psi)
\geq -N\log_2(1-\epsilon)
=\Omega(L^2).
\end{equation}

\subsection{Clifford lattice anomalies in dimension $p^2$}

Our Clifford lattice anomaly theorem (Theorem~\ref{thm:clifford-lattice-anomaly-lre}) was established for qudits of prime dimension $p$.
Interestingly, the conclusion need not hold when the local dimension is composite, even for Clifford lattice-anomalous symmetries.
A simple example is provided by the Clifford realization of electric--magnetic exchange in the $\mathbb Z_{p^2}$ toric code~\cite{TakahashiLiYoshida2026}.

To see this, consider the generalized Pauli operators $X$ and $Z$ on a $p^2$-dimensional qudit $\{|j\rangle\}_{j=0}^{p^2-1}$, satisfying $X|j\rangle=|j+1\rangle$, $Z|j\rangle=\omega^{j}|j\rangle$ and $ZX=\omega XZ$ with $\omega=e^{2\pi i/p^2}$.
Unlike $X$ and $Z$, their $p$-th powers commute,
\begin{equation}
[X^p,Z^p]=0.
\end{equation}
We can therefore construct a single-qudit stabilizer state $|+\rangle:=\frac{1}{\sqrt{p}}\sum_{k=0}^{p-1}|kp\rangle$ satisfying
\begin{equation}
X^p|+\rangle=|+\rangle,
\qquad
Z^p|+\rangle=|+\rangle.
\label{eq:p2-product-stabilizers}
\end{equation}
For the Clifford electric--magnetic exchange, one can verify that conjugation maps these stabilizers to products of $p$-th powers of generalized Pauli operators.
Consequently, the product state $|+\rangle^{\otimes n}$ is invariant under the symmetry, despite its nontrivial lattice anomaly.

This does not contradict our theorem or the integer quantization of the index~\cite{Aasen:2023pjk}.
The latter applies to systems of prime-dimensional qudits, whereas the local dimension here is $p^2$.
More fundamentally, a half-unit of information flow measured in units of a $p^2$-dimensional qudit corresponds to the transport of a $p$-dimensional degree of freedom.
Thus, the apparently fractional flow is still integer-quantized in units of $\log p$ and is not forbidden.
\footnote{
For the $\mathbb Z_{p^2}$ electric--magnetic exchange, the effective boundary Hilbert space subject to local stabilizer constraints can be reduced to a system of $p$-dimensional qudits by a local unitary transformation.
}

\section{Fractional flow from nonfactorizable constraints}

In the previous section, we showed that local Pauli stabilizer constraints cannot accommodate the fractional information flow associated with a Clifford lattice anomaly.
However, lattice-anomalous symmetries can admit symmetric SRE states when the induced boundary constraints are more general.
In this section, we examine how such constraints can support fractional information flow.
We begin with the non-Clifford lattice-anomalous symmetry constructed by Shirley et al.~\cite{Shirley:2025yji}, which admits a symmetric product state, and identify the structure of its effective boundary Hilbert space.
We then study the resulting constrained QCA and generalize the construction to realize fractional information flow of $1/m$.

\subsection{Emergent boundary constraints}
\label{subsec:shirley-constraints}

\begin{figure}[t]
                \centering
                \includegraphics[width=0.7\textwidth]{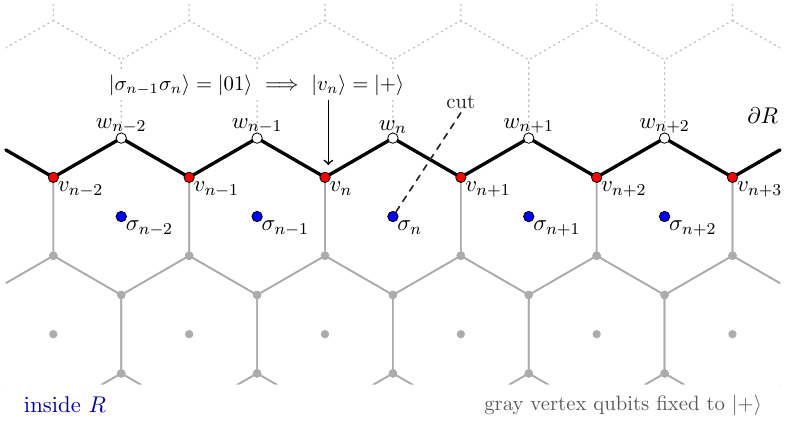}
                \caption{Boundary qubits retained when the interior of the truncated disk is fixed to the invariant product state.
                Each plaquette $\sigma_n$ touches $v_n,w_n,v_{n+1}$.
                The plaquette state $|\sigma_{n-1}\sigma_n\rangle=|01\rangle$ forces $v_n$ to remain in $|+\rangle$, whereas every $w_n$ remains free.
                The dashed cut lies after $\sigma_n,w_n$ and before $v_{n+1}$.}
                \label{fig:shirley-zigzag}
            \end{figure}

To build intuition for how fractional boundary flow can coexist with a symmetric product state, we first analyze the concrete example constructed in Ref.\,\cite{Shirley:2025yji}.
The system has a qubit on each plaquette and vertex of a honeycomb lattice, as illustrated in Fig.\,\ref{fig:shirley-zigzag}.
For each computational basis configuration of the plaquette qubits, domain walls run along edges separating $|0\rangle$ and $|1\rangle$ plaquettes.
The $\mathbb{Z}_2$ non-Clifford anomalous symmetry $U_g=S[\{\sigma_p\}_{p\in F}](\prod_{p\in F}X_p)$ first flips every plaquette qubit $|0\rangle\leftrightarrow|1\rangle$, and then the $S[\{\sigma_p\}_{p\in F}]$ part shifts each vertex qubit on a domain wall to the next vertex along that wall.
The direction is chosen so that, after the flip, the $|0\rangle$ domain lies to the left and the $|1\rangle$ domain to the right.
Vertex qubits away from domain walls remain in place.
It is straightforward to see that $U_g$ preserves the SRE state $(\bigotimes_{p\in F}|+\rangle_p)(\bigotimes_{v\in V}|+\rangle_v)$, as both the flip and these permutations preserve it.

If the symmetry $U_g$ is truncated to a disk $R$ and the interior vertex qubits are fixed to $|+\rangle$, its boundary hosts non-trivial information flow, which can be studied through the boundary qubits $v_j,w_j,\sigma_j$ in Fig.\,\ref{fig:shirley-zigzag}.
Along the boundary, we use the computational basis for the plaquette qubits and the $X$ basis for the vertex qubits,
\begin{align}
    |\sigma_j\rangle\in\{|0\rangle,|1\rangle\},
    \qquad
    |v_j\rangle,|w_j\rangle\in\{|+\rangle,|-\rangle\}.
\end{align}

When $|\sigma_{j-1}\sigma_j\rangle=|01\rangle$, the shift sends $v_j$ into the fixed interior, so $v_j$ must also be in $|+\rangle$.
Repeating the analysis for $|\sigma_{j-1}\sigma_j\rangle=|00\rangle,|10\rangle,|11\rangle$, we can now extract the effective one-dimensional dynamics of $\sigma_j,v_j,w_j$ on the boundary
\begin{equation}
\begin{array}{c|cc}
|\sigma_{j-1}\sigma_j\rangle & |v_j\rangle & |w_j\rangle \\ \hline
|00\rangle & |+\rangle,\ |-\rangle & |+\rangle,\ |-\rangle \\
|01\rangle & |+\rangle & |+\rangle,\ |-\rangle \\
|10\rangle & |+\rangle,\ |-\rangle & |+\rangle,\ |-\rangle \\
|11\rangle & |+\rangle,\ |-\rangle & |+\rangle,\ |-\rangle
\end{array}, \qquad \figbox{1.0}{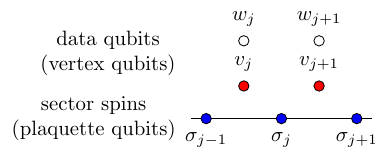}
\label{eq:shirley-local-constraint}.
\end{equation}
Here, the qubit $w_j$ is always unconstrained, whereas the allowed states of $v_j$ depend on the neighboring plaquette state $|\sigma_{j-1}\sigma_j\rangle$.

These constraints prevent the physical Hilbert space from having a simple tensor-product structure.
This can be clearly seen by counting the number of allowed states.
For a fixed neighboring plaquette state $|ab\rangle$, let $\mathcal H_{a,b}$ denote the allowed Hilbert space of the two qubits $v_j,w_j$.
Its dimension is encoded in the matrix
\begin{equation}
B_{ab}:=\dim\mathcal H_{a,b},
\qquad
B=
\begin{pmatrix}
4&4\\
2&4
\end{pmatrix},
\label{eq:shirley-constraint-matrix}
\end{equation}
where the sectors are ordered as $(1,0)$.
The entries are four when both qubits are free, and two when $v_j$ is fixed.

The matrix $B$ determines the dimension of the constrained Hilbert space on a chain.
For periodic boundary conditions, the number of allowed states is
\begin{equation}
\dim\mathcal H_{\mathrm{phys}}
=
\Tr(B^N)
=
(4+2\sqrt{2})^N+(4-2\sqrt{2})^N.
\label{eq:shirley-H-dimension}
\end{equation}
In particular, the effective Hilbert-space dimension per unit cell approaches $4+2\sqrt{2}$ in the thermodynamic limit.
This noninteger value shows that the constrained Hilbert space cannot be expressed as a tensor product of identical local Hilbert spaces.
Instead, its structure depends on the configurations of the sector spins.
More precisely, the physical Hilbert space takes the form
\begin{equation}
\mathcal H_{\mathrm{phys}}
=
\bigoplus_{\{\sigma_j\}}
\bigotimes_j\mathcal H_{\sigma_{j-1},\sigma_j}.
\label{eq:shirley-constrained-H}
\end{equation}
Here the direct sum runs over all configurations of the sector spins, while the tensor product describes the allowed qubit states within each sector.

The constrained Hilbert space can arise from local non-invertible projectors that exclude certain configurations depending on the sector spins.
In the present example, the constraint can be imposed by
\begin{equation}
\Pi_j
=
I-
|01\rangle\langle01|_{\sigma_{j-1},\sigma_j}
\otimes |-\rangle\langle-|_{v_j},
\label{eq:shirley-constraint-projector}
\end{equation}
with physical states satisfying $\Pi_j|\psi\rangle=|\psi\rangle$.
Unlike the Pauli stabilizer constraints in the previous section, these restrictions cannot be described by a local Pauli stabilizer group.
The resulting sector-dependent Hilbert space suggests a more general symmetry structure beyond conventional local unitary symmetries.

We note that the direct-sum structure~\eqref{eq:shirley-constrained-H} is quite general, not specific to this example.
For any one-dimensional system subject to local frustration-free commuting-projector constraints, the physical Hilbert space admits a decomposition of this form after suitable local basis changes and blocking of sites, as follows from the structure theorem of Bravyi and Vyalyi~\cite{BravyiVyalyi2005}.
The sector labels arise naturally from the decomposition of local commuting operator algebras, while the allowed Hilbert spaces depend on neighboring sectors.
Thus, Eq.\,\eqref{eq:shirley-constrained-H} provides a general framework for studying one-dimensional QCAs subject to local commuting-projector constraints.

\subsection{Half-qubit information flow}
\label{subsec:shirley-half-flow}

We now examine the boundary QCA acting on the constrained Hilbert space $\mathcal H_{\mathrm{phys}}$.
We denote this QCA by $\alpha$ and describe its action through local update rules for the sector spins and data qubits.

Under one application, all sector spins are flipped,
\begin{equation}
|\sigma_j'\rangle=X|\sigma_j\rangle.
\label{eq:shirley-sector-update}
\end{equation}
The data qubits transform according to
\begin{equation}
|w_j'\rangle=
\begin{cases}
|v_j\rangle, & |\sigma_j\rangle=|0\rangle,\\
|w_j\rangle, & |\sigma_j\rangle=|1\rangle,
\end{cases}
\label{eq:shirley-r-update}
\end{equation}
and
\begin{equation}
|v_j'\rangle=
\begin{cases}
|w_{j-1}\rangle, & |\sigma_{j-1}\rangle=|0\rangle,\\
|v_j\rangle, & |\sigma_{j-1}\sigma_j\rangle=|11\rangle,\\
|+\rangle, & |\sigma_{j-1}\sigma_j\rangle=|10\rangle.
\end{cases}
\label{eq:shirley-t-update}
\end{equation}
Here the primed variables denote the configuration after one application of $\alpha$, and all conditions on the right-hand sides refer to the initial sector spins.


These update rules preserve the constrained Hilbert space.
Recall that $v_j$ must be fixed to $|+\rangle$ whenever $|\sigma_{j-1}\sigma_j\rangle=|01\rangle$.
Since the sector spins are flipped, the same constraint applies to $v_j'$ when the initial plaquette state is $|10\rangle$.
The last line of eq.\,\eqref{eq:shirley-t-update} ensures that $|v_j'\rangle=|+\rangle$ in this case.
Thus, the evolution never produces a forbidden configuration.

The dynamics is also reversible.
Every unconstrained data qubit has a unique destination determined by the sector spins.
For example, the state of $w_j$ is transferred to $v_{j+1}'$ when $|\sigma_j\rangle=|0\rangle$, and remains at $w_j'$ when $|\sigma_j\rangle=|1\rangle$.
Similarly, the state of an unconstrained $v_j$ is transferred to $w_j'$ when $|\sigma_j\rangle=|0\rangle$, and remains at $v_j'$ when $|\sigma_{j-1}\sigma_j\rangle=|11\rangle$.
The initial configuration can therefore be recovered by reversing these local transfers and flipping the sector spins back.
Consequently, $\alpha$ defines a reversible, locality-preserving QCA on the constrained Hilbert space $\mathcal H_{\mathrm{phys}}$.

We can understand the fractional information flow directly from these update rules.
Consider a cut between cells $j$ and $j+1$.
When $|\sigma_j\rangle=|0\rangle$, the state of the unconstrained qubit $w_j$ crosses the cut and is transferred to $v_{j+1}'$,
\begin{align}
\figbox{1.0}{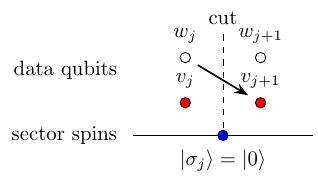}
\end{align}
When $|\sigma_j\rangle=|1\rangle$, no independent qubit crosses the cut to the right.
Since the sector spin flips after each application, these two situations alternate.

To make this observation more precise, consider applying the evolution twice.
The sector spins return to their original values, $|\sigma_j''\rangle=|\sigma_j\rangle$.
The resulting transformation of the data qubits is
\begin{equation}
|v_j''\rangle\otimes|w_j''\rangle
=
\begin{cases}
|w_{j-1}\rangle\otimes|v_j\rangle, & |\sigma_{j-1}\sigma_j\rangle\neq|01\rangle,\\
|+\rangle\otimes|w_{j-1}\rangle, & |\sigma_{j-1}\sigma_j\rangle=|01\rangle.
\end{cases}
\label{eq:shirley-two-step-update}
\end{equation}
The two cases correspond to whether the qubit $v_j$ is unconstrained or fixed by the local constraint.

This transformation has a particularly simple interpretation.
Let $T_w$ translate the unconstrained qubits $w_j$ by one cell to the right, leaving the sector spins and the qubits $v_j$ unchanged.
Define the projector onto the plaquette state $|01\rangle$,
\begin{equation}
P_j=
|01\rangle\langle01|_{\sigma_{j-1},\sigma_j},
\end{equation}
and the local circuit
\begin{equation}
V_2
=
\prod_j
\Big(
P_j+(I-P_j)\mathrm{SWAP}_{v_j,w_j}
\Big).
\label{eq:shirley-local-swap}
\end{equation}
When $v_j$ is fixed, the corresponding gate acts trivially.
Otherwise, it swaps the two unconstrained data qubits.
The circuit $V_2$ has finite depth and preserves the constrained Hilbert space.
It follows directly from eq.\,\eqref{eq:shirley-two-step-update} that
\begin{equation}
\alpha^2=V_2T_w
\qquad\text{on }\mathcal H_{\mathrm{phys}}.
\label{eq:shirley-root-translation}
\end{equation}
Thus, two applications of the constrained QCA are equivalent, up to a constraint-preserving FDLU, to translating one unconstrained qubit chain.

The relation $\alpha^2=V_2T_w$ suggests that a single application of $\alpha$ transports half a qubit across the boundary.
However, how can we characterize this fractional information flow directly?
For ordinary one-dimensional QCAs, the GNVW index measures the flow of quantum information across a spatial cut.
In the present setting, the nonfactorizable structure of the constrained Hilbert space makes it difficult to characterize this flow by a single number associated with the cut.

The key idea is to resolve the information flow according to the local sectors, replacing the usual scalar index by a matrix.
This matrix records how quantum information is transported between different sectors and allows us to recover a scalar measure of information flow.
Here, we illustrate this idea in our concrete example, leaving a systematic formulation of the general framework to an upcoming work~\cite{upcoming}.

The sector dependence of this information flow can be captured by a transport matrix $C$, whose entries are the multiplicities of quantum states transported across a cut, resolved by the sector before and after the update.
With the ordering $(1,0)$ for both input and output sectors, we obtain
\begin{equation}
C=
\begin{pmatrix}
0&2\\
1&0
\end{pmatrix},
\qquad
C^2=
\begin{pmatrix}
2&0\\
0&2
\end{pmatrix}.
\label{eq:shirley-flow-matrix}
\end{equation}
The off-diagonal structure reflects the flipping of the sector spin.
The entry $2$ represents the transport of one qubit, while the entry $1$ represents no independent qubit being transported.
After two applications, the sector returns to its original value and one qubit is transported in either sector.
The positive eigenvalue of $C$ is $\sqrt{2}$, giving a scalar information flow of
\begin{equation}
\nu(C)=\log_2\sqrt{2}=\frac12.
\label{eq:shirley-half-index}
\end{equation}

Another natural QCA is translation $T$ by one unit cell to the right.
Consider a cut between cells $j$ and $j+1$.
Under translation, the plaquette state at the cut changes from $|\sigma_j\rangle$ to $|\sigma_{j-1}\rangle$, while the data qubits $v_j,w_j$ are transported across the cut.
For a fixed plaquette state $|\sigma_{j-1}\sigma_j\rangle=|ab\rangle$, the number of allowed states of these data qubits is precisely $B_{ab}=\dim\mathcal H_{a,b}$.
Thus, the sector-resolved transport matrix for translation is
\begin{equation}
C(T)=B=
\begin{pmatrix}
4&4\\
2&4
\end{pmatrix}.
\end{equation}
The corresponding information flow is
\begin{equation}
\nu(T)=\log_2(4+2\sqrt{2}),
\label{eq:shirley-translation-index}
\end{equation}
which is not an integer.

Combining the fractional-flow QCA $\alpha$ and the unit translation $T$, we obtain a family of QCAs whose transport matrices and scalar indices are
\begin{equation}
C_{a,b}=C^aB^b,
\qquad
\nu(C_{a,b})
=
\frac{a}{2}
+
b\log_2(4+2\sqrt{2}),
\qquad a,b\in\mathbb Z.
\label{eq:shirley-general-flow}
\end{equation}
Thus, the constrained Hilbert space supports a richer set of information flows than an ordinary qubit chain, for which the GNVW index is integer-quantized.

The central idea here is to promote the conventional scalar QCA index to a matrix-valued characterization of information flow.
This generalization arises naturally for QCAs acting on nonfactorizable Hilbert spaces, where the available local degrees of freedom depend on neighboring sectors.
The matrix $B$ characterizes the structure of the constrained Hilbert space, while the matrix $C$ describes the sector-dependent transport of quantum information.
Although we have illustrated this construction for a particular model, the description in terms of $B$ and $C$ is much more general.
In forthcoming work, we will develop a systematic framework for one-dimensional constrained QCAs based on these matrices, including their composition laws and the classification of possible information flows.

\subsection{Generalization to fractional flow of $1/m$}
\label{subsec:fractional-flow-m}

The preceding construction admits a generalization to fractional information flow of $1/m$ for any integer $m\geq 2$.
We replace the binary sector spin by an $m$-valued spin $c_j\in\mathbb Z_m$, while retaining the two data qubits $v_j,w_j$.
The allowed configurations satisfy the local constraints
\begin{equation}
c_j-c_{j-1}=0\ \text{or}\ 1\pmod m,
\label{eq:m-clock-admissibility}
\end{equation}
and
\begin{equation}
(c_{j-1},c_j)=(a,a+1),\quad 0\leq a\leq m-2
\quad\Longrightarrow\quad
|v_j\rangle=|+\rangle.
\label{eq:m-valley-constraint}
\end{equation}
Thus, $v_j$ is unconstrained when neighboring sector spins are equal or form the pair $(m-1,0)$, while $w_j$ is always unconstrained.
For $m=2$, setting $c_j=\sigma_j$ reproduces the previous construction.

The QCA, denoted by $\alpha_m$, cyclically shifts the sector spins,
\begin{equation}
c_j'=c_j-1\pmod m,
\label{eq:m-clock-update}
\end{equation}
and transforms the data qubits according to
\begin{equation}
|w_j'\rangle=
\begin{cases}
|v_j\rangle, & c_j=0,\\
|w_j\rangle, & c_j\neq0,
\end{cases}
\qquad
|v_j'\rangle=
\begin{cases}
|w_{j-1}\rangle, & c_{j-1}=0,\\
|v_j\rangle, & c_{j-1}\neq0,\ c_j\neq0,\\
|+\rangle, & c_{j-1}\neq0,\ c_j=0.
\end{cases}
\label{eq:m-data-update}
\end{equation}
Here the conditions refer to the sector configuration before the update.
These rules preserve the local constraints and are reversible.
In particular, when a previously fixed qubit becomes unconstrained, it receives the state of a neighboring qubit, while a qubit becoming fixed transfers its state elsewhere.
Thus, $\alpha_m$ defines a reversible QCA on the constrained Hilbert space.

After $m$ applications, all sector spins return to their original values.
Each cell undergoes exactly one transfer, and the resulting transformation is
\begin{equation}
|v_j^{(m)}\rangle\otimes|w_j^{(m)}\rangle
=
\begin{cases}
|w_{j-1}\rangle\otimes|v_j\rangle, & v_j\text{ unconstrained},\\
|+\rangle\otimes|w_{j-1}\rangle, & v_j\text{ fixed}.
\end{cases}
\label{eq:m-step-update}
\end{equation}
Thus, the $m$-step evolution translates the unconstrained qubits $w_j$ by one cell, up to local swaps of the data qubits that preserve the constraints.

The corresponding sector-resolved transport matrix is a weighted cyclic permutation matrix,
\begin{equation}
(C_m)_{a+1,a}=1\quad(1\leq a<m),
\qquad
(C_m)_{1,m}=2,
\label{eq:m-flow-matrix}
\end{equation}
with all other entries zero, where the sectors are ordered as $(m-1,m-2,\ldots,0)$.
The factor of two appears once in every complete cycle, giving
\begin{equation}
C_m^m=2I.
\label{eq:m-flow-root}
\end{equation}
The positive eigenvalue of $C_m$ is $2^{1/m}$, and hence the information flow is
\begin{equation}
\nu(C_m)=\log_2 2^{1/m}=\frac1m.
\label{eq:m-fractional-index}
\end{equation}

\section{Outlook} \label{sec:conclusion}

Lattice anomalies can obstruct onsiteability of symmetry operators while admitting symmetric short-range entangled (SRE) states, in contrast to conventional 't Hooft anomalies that obstruct both SRE states and onsiteability.
Fractional boundary information flow in lattice anomalies, however, presents an apparent puzzle, since such flow is forbidden for ordinary one-dimensional QCAs.

The key to resolving this puzzle is to understand the emergent constraints on the boundary degrees of freedom.
Our results suggest that the structure of emergent boundary constraints plays a central role in understanding lattice anomalies.
The Clifford obstruction points to the limitations of conventional unitary symmetry constraints, demonstrating that local Pauli stabilizers cannot accommodate fractional flow in a symmetric SRE state.
Our analysis of the fractional-flow QCA further supports this viewpoint, demonstrating how local non-invertible constraints lead to nonfactorizable structure and allow fractional information flow while remaining compatible with SRE states in the bulk.

These observations motivate several directions for future investigation, as discussed below.

\paragraph{Clifford obstructions and electric--magnetic duality:}

Another intriguing observation concerns the microscopic realization of electric--magnetic exchange in the toric code.
As shown in our companion work~\cite{TakahashiLiYoshida2026}, the order-two exchange of electric and magnetic anyons cannot be realized by an order-two Clifford operation in the $\mathbb Z_2$ toric code, even though an order-four Clifford realization exists.
This result and the present obstruction to symmetric stabilizer SRE states both point to special restrictions associated with Clifford operations, although they arise in different settings.
Whether these observations are connected by a deeper underlying principle remains an interesting open question.

\paragraph{Non-orientable manifolds:}

Lattice anomalies may have an interesting manifestation when the symmetry action is extended to a system supported on a non-orientable manifold.
As a concrete example, let us consider a unitary $U$ with a fractional boundary flow of $1/2$, as in the electromagnetic exchange symmetry~\cite{Tu:2025bqf, TakahashiLiYoshida2026} and the model of Shirley et al.~\cite{Shirley:2025yji}, and attempt to extend its action to the real projective plane $\mathbb{RP}^2$.

Recall that $\mathbb{RP}^2$ can be obtained from a disk by identifying antipodal points on its boundary.
Starting with a locally defined action of $U$ on the disk, we may attempt to extend its action over the entire manifold.
Upon the antipodal identification, the two fractional boundary flows add rather than cancel due to the non-orientability of the manifold.
We thus expect a residual one-dimensional QCA with an integer flow of $1/2+1/2=1$ along a non-contractible loop.

While such an integer flow is perfectly admissible for a one-dimensional QCA, its realization by a two-dimensional finite-depth quantum circuit on $\mathbb{RP}^2$ is anomalous.
Indeed, Freedman and Hastings~\cite{FreedmanHastings2020} showed that a single shift along a non-contractible loop on $\mathbb{RP}^2$ cannot be realized by a finite-depth quantum circuit acting on a tensor-product Hilbert space.
The apparent tension may be resolved by recalling that the fractional boundary flow of $U$ is defined in the presence of constraints.
This observation suggests a connection between lattice anomalies and the torsion invariants of QCAs on non-orientable manifolds.

\paragraph{One-dimensional constrained QCA:}

Our analysis naturally motivates a more general study of QCAs acting on constrained Hilbert spaces.
As discussed earlier, one-dimensional systems with local commuting-projector constraints admit a general decomposition into direct sums of tensor-product Hilbert spaces labeled by local sectors.
Such a structure allows locality-preserving dynamics with properties that are absent in ordinary QCAs, including fractional information flow.
It would be interesting to develop a systematic classification of constrained QCAs and understand how their possible information flows depend on the underlying constraints.

\paragraph{Fault-tolerant logical gate as constrained QCA:}

More broadly, constrained QCAs may provide a useful framework for studying fault-tolerant logical gates in quantum error-correcting codes.
For example, consider the toric code and impose all vertex and plaquette stabilizers as local constraints.
The resulting constrained Hilbert space is precisely the ground-state space of the toric-code Hamiltonian.
A locality-preserving transformation on this constrained Hilbert space can induce a unitary logical operation on the encoded quantum information.
Interestingly, some logical operations can be implemented by finite-depth local unitary circuits, while others may require more general finite-depth quantum channels, even though their action on the code space is unitary.
Extending the study of constrained QCAs to higher dimensions and more general topological quantum codes may therefore provide a useful perspective on the classification and implementation of fault-tolerant logical gates.

\section*{Acknowledgement}

We thank Dominic Else, Wenjie Ji, Wilbur Shirley, Yi-Ting Tu, and Carolyn Zhang for useful discussions.
Research at Perimeter Institute is supported in part by the Government of Canada through the Department of Innovation, Science and Economic Development and by the Province of Ontario through the Ministry of Colleges and Universities.
This work was supported by the RIKEN TRIP initiative and JSPS KAKENHI Grant Number 23KJ1154, 24K17047.

\appendix

\section{The index on a finite annulus}
\label{app:periodic-lift}

The proof of the Clifford obstruction theorem uses the integer quantization and composition properties of the ordinary GNVW index~\cite{Gross:2011yvb}.
Here, we extend the constrained boundary QCA $\alpha$, constructed on a finite annulus in section~\ref{subsec:emergent-stabilizers}, to an infinite chain,
and explain how it can be reduced to an ordinary QCA.

\begin{figure}[t]
\centering
\includegraphics[width=\textwidth]{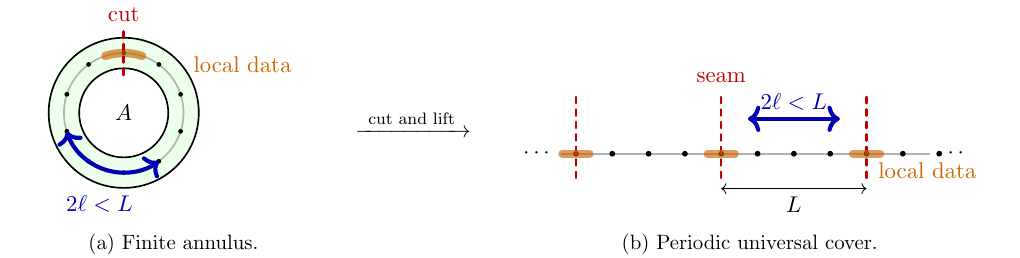}
\caption{
Periodic extension of the constrained boundary QCA.
The local stabilizer generators and QCA transformation rules on the finite annulus are repeated along an infinite chain with period $L$.
The local rules crossing the cut connect adjacent copies, preserving the original locality structure.
}
\label{fig:periodic-lift}
\end{figure}

The basic idea is to cut and glue the finite annulus periodically to construct an infinite chain.
Recall that the constrained QCA $\alpha$ on the annulus $A$ is reversible and locality-preserving on the logical algebra associated with the local Pauli stabilizer group $\overline{\mathcal S}_A$.
We can regard the annulus $A$ as a one-dimensional periodic chain by grouping the qudits.
We then cut the annulus and glue infinitely many copies together, periodically extending the stabilizer constraints and the QCA dynamics across the seams, as illustrated in Fig.~\ref{fig:periodic-lift}.
We denote the resulting infinite-chain constrained QCA by $\widetilde{\alpha}$ and its stabilizer group by $\widetilde{\mathcal S}_A$.
As explained below, $\widetilde{\alpha}$ can be reduced to an ordinary QCA $\beta$.
The index of the original annular QCA can then be defined through this extension,
\begin{equation}
\ind_{\overline{\mathcal S}_A}(\alpha)
:=
\ind(\beta).
\label{eq:annular-index-definition}
\end{equation}

There is, however, a subtlety in defining this periodic extension $\tilde{\alpha}$ directly from the constrained QCA $\alpha$.
The stabilizer generators and the transformation rules may involve operators whose supports cross the chosen cut, so their extension to the infinite chain is not immediately unique.
One possible resolution is to consider different choices of the cut.
For any operator supported within a sufficiently small interval, we can choose the cut away from its support and determine its evolution unambiguously.
These local rules can then be used to construct the evolution on larger operators, although their consistency may require additional justification.

A more direct approach is to perform the periodic extension at the level of the original microscopic system.
Instead of lifting the abstract constrained QCA $\alpha$, we cut and glue the disk $R$ together with the concrete truncated symmetry $U|_R$.
Equivalently, we extend the microscopic evolution $W_{AB}=V^\dagger(U|_R)V$.
\footnote{
If necessary, we may remove a small disk around the center of $R$ before gluing, introducing an additional inner boundary.
The resulting inner and outer boundary dynamics are independent because the stabilizer constraints and their evolution are local, and the two boundaries can be separated by a large distance.
We can therefore restrict attention to the outer boundary.
}
We then fix the interior degrees of freedom to $|0\rangle$ and repeat the stabilizer construction of section~\ref{subsec:emergent-stabilizers}.
Since the stabilizer generators are obtained by applying $W_{AB}$ at most $m-1$ times to single-site $Z$ operators, their supports, as well as those of their orbits after $m$ applications, depend only on the circuit within a bounded neighborhood.
The periodic extension preserves these neighborhoods and hence the invariance of the stabilizer constraints.
This directly defines the local stabilizer constraints and the QCA $\widetilde{\alpha}$ on the infinite chain.

We can now apply the structure theorem for one-dimensional Pauli stabilizer groups in Ref.\,\cite[Theorem~4.5]{Aasen:2023pjk}.
After local Clifford transformations, the stabilizer constraints reduce to independent Ising chains and decoupled local constraints.
For fixed $L$, periodicity ensures that all finite Ising chains have uniformly bounded lengths, so their encoded qudits can be localized by a finite-depth Clifford circuit.
Infinite Ising chains contribute only classical degrees of freedom to the local logical algebra, as the corresponding logical $X$ operators have infinite support.
These classical degrees of freedom can be fixed to their values in the all-zero state, since the constraints are $Z$-type and the dynamics in $A_1$ agrees locally with $\widetilde U$, which preserves the all-zero state.
Removing the fixed degrees of freedom, we thus obtain an ordinary QCA $\beta$ on a tensor product of $p$-dimensional qudits.
The usual GNVW index is integer-valued and additive under composition~\cite{Gross:2011yvb}.
Hence, using the same reduction for all powers of $\alpha$, we obtain
\begin{equation}
\ind_{\overline{\mathcal S}_A}(\alpha)\in\mathbb Z,
\qquad
\ind_{\overline{\mathcal S}_A}(\alpha^m)
=
m\ind_{\overline{\mathcal S}_A}(\alpha).
\label{eq:constrained-index-power}
\end{equation}

It remains to identify the index of $\alpha^m$ with the original boundary QCA index $m_0$.
Recall that the stabilizer constraints are supported in $A_1$, whereas $W_{AB}^m$ acts as the original boundary QCA $U_{\mathrm{QCA}}^{(A)}$ in $A_3$ and trivially elsewhere.
The same separation holds in the infinite-chain extension, so $\widetilde{\alpha}^m$ acts as the ordinary boundary QCA on the unconstrained degrees of freedom in $A_3$ and as the identity on the remaining logical degrees of freedom.
The same holds for $\beta^m$, since the reduction to an ordinary QCA involves only $A_1$.
Since the ordinary QCA index depends only on the local information flow, its value is unchanged by the periodic extension for a sufficiently large annulus.
Consequently,
\begin{equation}
\ind_{\overline{\mathcal S}_A}(\alpha^m)
=
\ind\bigl(U_{\mathrm{QCA}}^{(A)}\bigr)
=
m_0.
\label{eq:annular-index-boundary}
\end{equation}
Combining these results, we conclude that
\begin{equation}
m_0
=
m\ind_{\overline{\mathcal S}_A}(\alpha)
\in m\mathbb Z,
\end{equation}
as required in the main proof.

\mciteSetMidEndSepPunct{}{\ifmciteBstWouldAddEndPunct.\else\fi}{\relax}
\bibliographystyle{JHEP}
\bibliography{main.bib}
\end{document}